\documentclass[aps,preprint,notitlepage,superscriptaddress,longbibliography,showkeys]{revtex4-2}

\usepackage{amsmath,amssymb}
\usepackage{graphicx}
\usepackage{booktabs}
\usepackage{colortbl}
\usepackage{xcolor}
\usepackage{siunitx}
\usepackage[version=4]{mhchem}
\usepackage[hidelinks]{hyperref}
\usepackage{fourier}

\begin{document}
\linespread{1.0}\selectfont

\title{Nozzle-Free Printing of Carbon-Black Traces by Angle-Steered Acoustic Jetting}

\author{Md Aminul Islam}
\affiliation{Medically Advanced Devices Laboratory, Department of Mechanical and Aerospace Engineering, University of California San Diego, La Jolla, CA 92093, USA}
\affiliation{College of Engineering, Department of Mechanical Engineering, San Diego State University, San Diego, CA 92182, USA}

\author{Sara Adibi}
\affiliation{College of Engineering, Department of Mechanical Engineering, San Diego State University, San Diego, CA 92182, USA}

\author{James Friend}
\email{jamesfriend@wustl.edu}
\affiliation{Medically Advanced Devices Laboratory, Department of Mechanical and Aerospace Engineering, University of California San Diego, La Jolla, CA 92093, USA}
\affiliation{Medically Advanced Devices Laboratory, Department of Mechanical Engineering and Materials Science, Washington University in St.\ Louis, St.\ Louis, MO 63130, USA}

\begin{abstract}
Surface acoustic wave jetting is used to eject and steer droplets of aqueous carbon-black ink to print continuous lines on polyethylene terephthalate (PET), polyimide (Kapton), glass, and paper without a nozzle. Each deposition cycle begins with the same five steering settings, followed by additional droplets to close the gaps between them.  Across 20 single-cycle traces, dried ink line lengths are compared with the geometric span predicted from the measured ejection angles and source-to-substrate distance. Dried lengths average 79\% of this span on PET, 89\% on Kapton, 105\% on glass, and 136\% on paper. The mean maximum line width ranges from 1.39 to 3.71~mm. Increasing the number of cycles from one to five broadens the median line width by factors of 1.33--2.91 and reduces median two-probe resistance by factors of 3.95--249. Carbon black traces after five passes on glass have the lowest median resistance but vary from 2.73 to 980~k$\Omega$. A simple demonstration of a working device is shown with a printed PET trace that completes a circuit and lights a light-emitting diode. The results quantify differences in line dimensions and resistance across substrates for the printing procedure tested.

\end{abstract}

\maketitle

\section{Introduction}

Printing conductive inks through a nozzle requires particles small enough to pass through the nozzle and an ink formulation that permits reliable droplet ejection. Evaporation of the liquid carrier can also cause clogging \cite{Derby2010,Lohse2022,Secor2025,DeGans2004}. The ink's flow properties must therefore be matched to the printhead and its operating conditions, a familiar problem to researchers working on inkjet printing over the years \cite{Lohse2022}, including those used for picoliter drop-on-demand printing \cite{Kamyshny2014,Kamyshny2019,You2024}. Reliable ejection alone, however, does not ensure a uniform printed line. After deposition, the droplets must spread and merge to form a continuous trace, whose final width and shape depend on their interaction with the substrate and subsequent drying \cite{Soltman2008,Stringer2010}.

Surface acoustic waves can eject droplets directly from a liquid reservoir without a nozzle, reducing the risk of clogging. The jetting itself has been characterized across a range of actuation conditions, from pulse-driven jet formation of capillary bridges to continuously tunable ejection and thin-film devices that reach wide jetting angles \cite{Bhattacharjee2011,Li2020,Ning2023}. The jet breaks into drops by the usual capillary route \cite{Eggers2008}; at higher acoustic input the same platform atomizes the fluid source to produce very small droplets instead of jets \cite{2006-APL-FordeFriendWilliamson,Friend:2008sf,Collignon:2018cs,Roudini2023}, and the streaming that drives both is in the fast-streaming regime \cite{Orosco2022}. Within surface acoustic wave jetting, Connacher \emph{et al.} showed that ejection is not confined to the Rayleigh angle, a relatively narrow $23^\circ$ measured from a normal to the ejection surface when using water. Driving two opposing focused interdigital transducers asymmetrically sets a signed ejection angle through the balance of acoustic streaming against surface tension and gravity \cite{Connacher2020}. Compact drive electronics now make the approach conveniently portable \cite{Huang2021}.

Acoustic jetting is one of several routes to orifice-free deposition. Acoustophoretic printing detaches drops from a nozzle-free reservoir across a wide viscosity range \cite{Foresti2018}; such nozzle-free acoustic droplet ejection has been applied to concentrated bioinks and tumor models \cite{Jentsch2021,ChenK2021}, and the broader role of acoustics in additive manufacturing has been recently reviewed \cite{Chen2025}. Laser-induced forward transfer produces small droplets and consequent features, but needs a donor film prepared for each material and location \cite{Serra2019,Theodorakos2019,Turkoz2018}. Electrospray and electrohydrodynamic methods generate drops without an orifice but the subsequent motion of the drops in the electric field is poorly controllable \cite{Kang2026,Khalil2025}.

In companion work, we characterized droplet delivery using deionized water as a Newtonian fluid \cite{Islam2026}. That study related the transducer drive ratio to relative landing position and tested a calibration obtained on six collection dates against measurements on two later dates. Positions were measured relative to a droplet ejected with equal drive to the two transducers, rather than relative to a fixed target. The study therefore addressed prediction and repeatability of relative deposition positions. Here, the emphasis is on the dimensions and electrical resistance of dried carbon-black traces deposited on different substrates.

The longer-term motivation is a compact device that prints conductive lines without mechanically translating a nozzle, enabling rapid printing from a handheld source on a variety of surfaces. Here, we compare traces printed on flexible, impermeable substrates like polyethylene terephthalate (PET) and polyimide (Kapton), porous substrates like paper, and rigid, impermeable substrates like glass, all using the same ink, source-to-substrate distance, and initial steering settings. Substrate control of printed-conductor morphology is well established for nozzle-based methods, where porosity, roughness and wetting govern ink transfer and final conductivity \cite{Openetal2022}. It has not been characterized for a nozzle-free, electronically steered process, where the initial steering settings are common across substrates, while subsequent gap-filling ejections depend on the observed continuity of each trace.

We measure dried trace length, width, area, and two-probe resistance. Trace length is compared with the geometric span calculated from the measured limiting ejection angles and the source-to-substrate distance. Repeated deposition cycles are then used to examine changes in line dimensions and resistance. Finally, a printed trace is used to complete a circuit containing a light-emitting diode. Ejection angles were measured from the videos of the printing experiments; absolute placement against a fixed external target was not tested.

\section{Results and Discussion}

\subsection{Angle-steered printing procedure}

\begin{figure}[t]
  \centering
  \includegraphics[width=\textwidth, height=0.72\textheight, keepaspectratio]{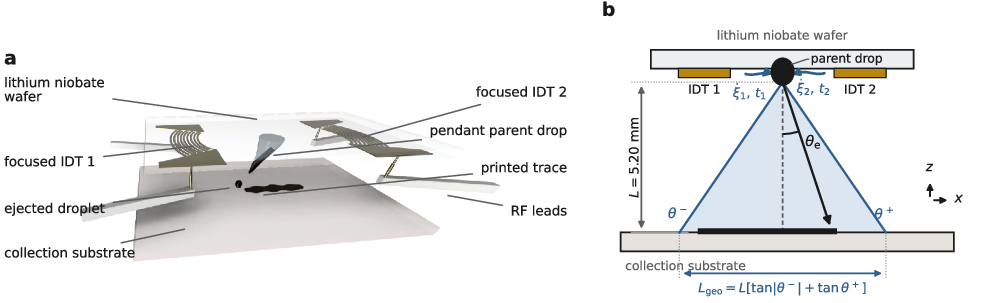}
  \caption{\textbf{Angle-steered acoustofluidic printing.} (a)~Two opposing focused interdigital transducers on a lithium niobate chip direct acoustic energy into a pendant parent drop. Ejected droplets form a trace on the receiving substrate. (b)~Side-view geometry. Transducer $i$ is driven at focal vibrational velocity $\dot{\xi}_i$ for duration $t_i$. The ejection angle $\theta_\mathrm{e}$ is measured from the vertical, with equal actuation defining $\theta_\mathrm{e}=0$. The source-to-substrate distance is $L=\SI{5.20}{mm}$. The geometric span $L_\mathrm{geo}$ is calculated from the limiting angles using Eq.~\eqref{eq:lgeo}; $L_f$ is the measured dried trace length. For illustration, the shaded wedge extends between $\theta^- = \SI{-33}{\degree}$ and $\theta^+ = \SI{33}{\degree}$.}
  \label{fig:setup}
\end{figure}

A focused surface acoustic wave device ejects droplets from a pendant parent drop toward a substrate at a source-to-substrate distance of $L=\SI{5.20}{mm}$ (Figure~\ref{fig:setup}). The ratio of the two transducers' vibrational velocities is varied to steer the ejection direction. Each \emph{deposition cycle} begins with five ejections at the prescribed drive ratios, starting with equal actuation of the two transducers. Additional droplets are then deposited in gaps until a continuous trace is obtained. The five initial ejections and any gap-filling ejections together constitute one cycle; $N$ denotes the number of cycles applied to a trace.

The ink, source-to-substrate distance, and five initial drive ratios were the same for all four substrates. The number of gap-filling ejections was not recorded, so a cycle does not represent a fixed number of droplets or a fixed ink volume, but instead represents a process until a contiguous line was formed.

\subsection{Dried trace length compared with the geometric span}
\label{sec:lambda}

The simple geometric model predicts a span on the substrate from the source-to-substrate distance $L$ and the measured limiting ejection angles, $\theta^-<0$ and $\theta^+>0$:
\begin{equation}
L_\mathrm{geo}=L\left[\tan\lvert\theta^-\rvert+\tan\theta^+\right].
\label{eq:lgeo}
\end{equation}
We call $L_\mathrm{geo}$ the \emph{geometric span}. It is calculated separately for each trace using $L=\SI{5.20}{mm}$ and that trace's measured angles, without fitted parameters. The ratio
\begin{equation}
\Lambda=\frac{L_f}{L_\mathrm{geo}}
\label{eq:lambda}
\end{equation}
compares the measured dried trace length $L_f$ with the geometric span. Values of $\Lambda$ above and below unity indicate a trace longer and shorter than the geometric prediction, respectively.

\begin{figure}[t]
  \centering
  \includegraphics[width=0.98\textwidth, height=0.72\textheight, keepaspectratio]{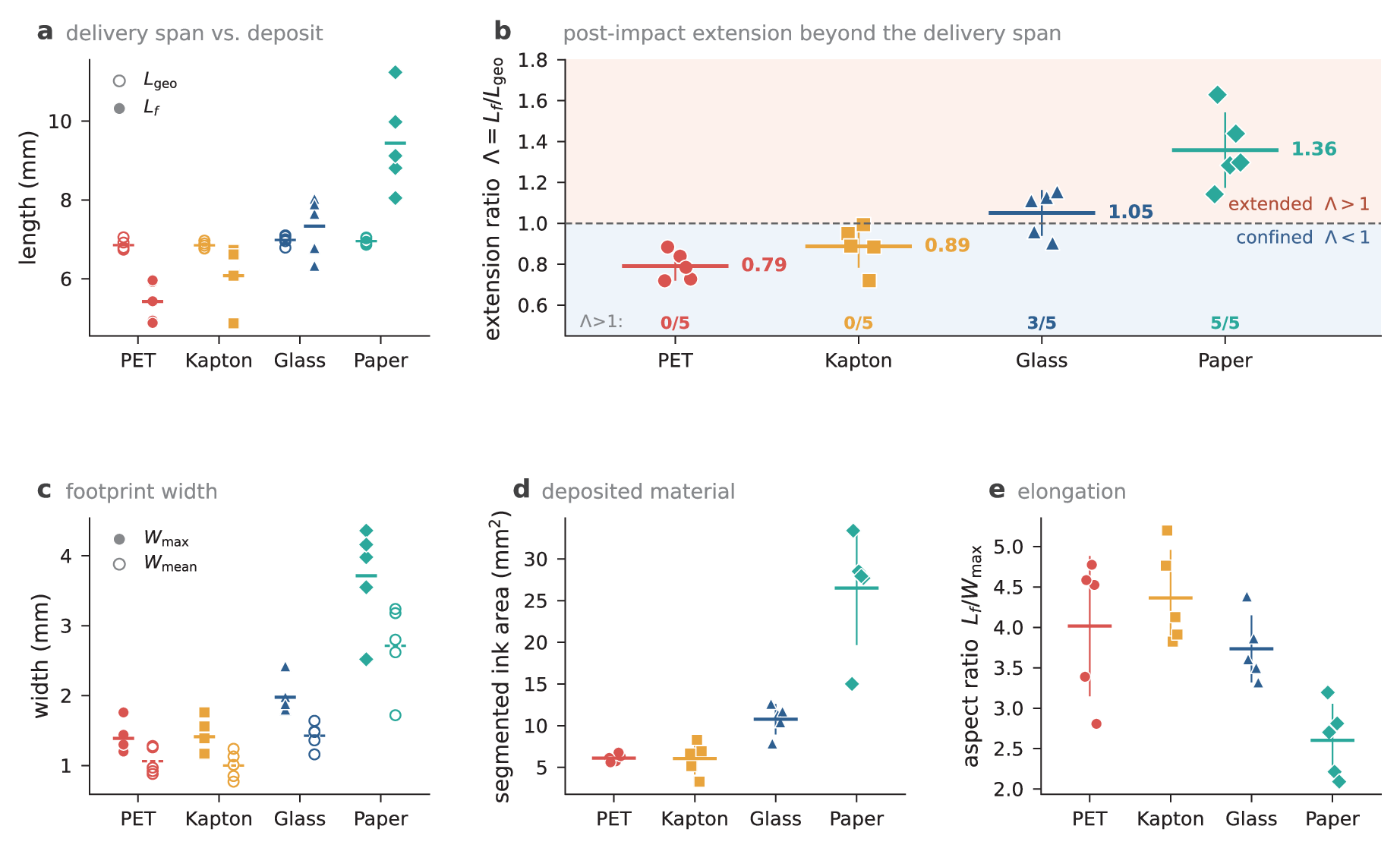}
  \caption{\textbf{Dimensions of dried traces after one deposition cycle.} (a)~Geometric span $L_\mathrm{geo}$, open symbols, and measured trace length $L_f$, filled symbols, for five traces per substrate. (b)~Ratio $\Lambda=L_f/L_\mathrm{geo}$. The dashed line at $\Lambda=1$ marks agreement between the measured and predicted lengths. Values above and below it indicate traces longer and shorter than the geometric span, respectively. (c)~Maximum width $W_\mathrm{max}$, filled symbols, and mean width $W_\mathrm{mean}$, open symbols. (d)~Area covered by dried ink. (e)~Aspect ratio $L_f/W_\mathrm{max}$. All five traces are shown; horizontal bars and whiskers indicate the mean and one standard deviation. Individual measurements are listed in Supporting Information Table~S4.}
  \label{fig:morph}
\end{figure}

Figure~\ref{fig:morph}b and Table~\ref{tab:morph} report the measurements for all twenty traces. The mean values of $\Lambda$ are $0.79\pm 0.07$ for PET, $0.89\pm 0.10$ for Kapton, $1.05\pm 0.11$ for glass, and $1.36\pm 0.18$ for paper. These correspond to dried trace lengths averaging 79\%, 89\%, 105\%, and 136\% of the geometric span. No overlap is observed between the PET and paper values in this dataset.

The magnitudes of the measured limiting angles range from \SI{32.1}{\degree} to \SI{34.8}{\degree}. The total angular range is \SIrange{65.9}{68.7}{\degree}, giving geometric spans of \SIrange{6.74}{7.10}{mm}. In comparison, the substrate mean dried trace lengths range from \SI{5.43}{mm} to \SI{9.44}{mm}. Thus, the variation in geometric span is much smaller than the observed differences in trace length. The measurements describe the final deposits but do not separate the effects of deposition volume, flight, spreading, and drying. Going from PET to Kapton to glass is consistent with progressively more post-impact spreading, and switching to paper is consistent with ink being redistributed into the fiber network, producing even more spreading of the ink.

\begin{table}[t]
\centering
\caption{Dimensions of dried traces after one deposition cycle. Values are means $\pm$ standard deviations for five traces per substrate. The geometric span $L_\mathrm{geo}$ is calculated separately for each trace from its measured limiting ejection angles using Eq.~\eqref{eq:lgeo}.}
\label{tab:morph}
\small
\begin{tabular}{@{}lcc@{}}
\toprule
 & PET & Kapton \\
\midrule
$L_\mathrm{geo}$ (mm)      & $6.86 \pm 0.13$  & $6.85 \pm 0.09$ \\
$L_f$ (mm)                 & $5.43 \pm 0.52$  & $6.08 \pm 0.74$ \\
$W_\mathrm{max}$ (mm)      & $1.39 \pm 0.23$  & $1.41 \pm 0.25$ \\
$W_\mathrm{mean}$ (mm)     & $1.06 \pm 0.19$  & $1.00 \pm 0.19$ \\
Ink area (mm$^2$)          & $6.12 \pm 0.47$  & $6.07 \pm 1.92$ \\
$L_f/W_\mathrm{max}$       & $4.01 \pm 0.84$  & $4.36 \pm 0.53$ \\
$\Lambda$                  & $0.79 \pm 0.07$  & $0.89 \pm 0.10$ \\
Traces with $\Lambda>1$    & 0/5              & 0/5 \\
\midrule
 & Glass & Paper \\
\midrule
$L_\mathrm{geo}$ (mm)      & $6.98 \pm 0.12$  & $6.96 \pm 0.08$ \\
$L_f$ (mm)                 & $7.34 \pm 0.74$  & $9.44 \pm 1.22$ \\
$W_\mathrm{max}$ (mm)      & $1.98 \pm 0.26$  & $3.71 \pm 0.73$ \\
$W_\mathrm{mean}$ (mm)     & $1.43 \pm 0.18$  & $2.71 \pm 0.61$ \\
Ink area (mm$^2$)          & $10.78 \pm 1.82$ & $26.51 \pm 6.84$ \\
$L_f/W_\mathrm{max}$       & $3.73 \pm 0.41$  & $2.60 \pm 0.45$ \\
$\Lambda$                  & $1.05 \pm 0.11$  & $1.36 \pm 0.18$ \\
Traces with $\Lambda>1$    & 3/5              & 5/5 \\
\bottomrule
\end{tabular}
\end{table}

\subsection{Deposits formed by isolated droplets}
\label{sec:spread}

\begin{figure}[t]
  \centering
  \includegraphics[width=\textwidth, height=0.72\textheight, keepaspectratio]{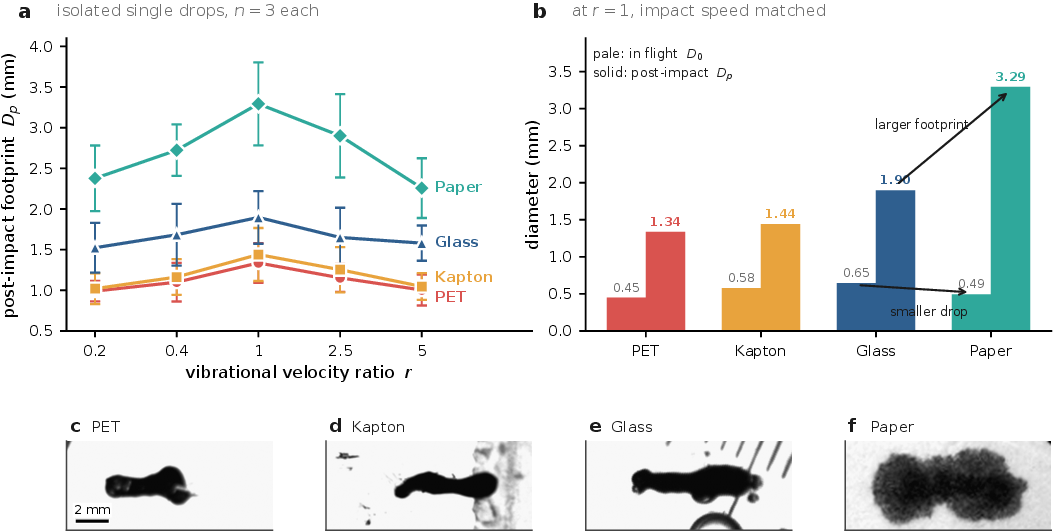}
  \caption{\textbf{Isolated-droplet deposits and dried printed traces.} (a)~Wet deposit diameter $D_p$ against vibrational velocity ratio $r$. Points and whiskers show the mean and one standard deviation of three isolated ejections. (b)~Comparison at $r=1$, where mean measured exit speeds differ by less than \SI{5}{\percent}. Pale bars show in-flight diameter $D_0$ and solid bars show wet deposit diameter $D_p$. The droplets deposited on paper have a smaller mean $D_0$ than those deposited on glass but a \SI{74}{\percent} larger mean $D_p$. The wet deposits were measured a few seconds after landing, not at the instant of maximum spreading. Individual measurements are in Supporting Information Table~S10. (c--f)~Representative dried traces on PET, Kapton, glass, and paper after one deposition cycle. Each image was calibrated using its own ruler, rotated to align the trace axis, and cropped to a common field of view of \SI{12.0}{mm} $\times$ \SI{5.2}{mm}; the \SI{2}{mm} scale bar applies to all four images. Processing was limited to rotation, cropping, and a linear grayscale adjustment for each panel. Ruler marks and a separate dried droplet remain visible in (e), and substrate background structure is visible in (d). No features were added or removed.}
  \label{fig:spread}
\end{figure}

Isolated droplets were deposited on each substrate in a separate session using the same nominal actuation settings as the printing experiments. Three ejections were recorded at each of the five drive ratios on each substrate, giving sixty events (Figure~\ref{fig:spread}a,b and Supporting Information Table~S10). Jet exit speed $U$ and in-flight droplet diameter $D_0$ were measured from the high-speed recordings. The wet deposit diameter $D_p$ was measured a few seconds after landing, and before drying.

Mean exit speed was highest at the balanced input condition into the focusing IDTs, approximately \SI{0.96}{m.s^{-1}}, and fell to approximately \SI{0.23}{m.s^{-1}} at the most asymmetric drive settings. At a fixed ratio, mean exit speeds differed among the substrate measurement sets; those differences are reported rather than assigned to sampling alone.

At each drive ratio, the mean wet deposit diameter increased in order from PET, Kapton, and glass to paper. At $r=1$, the mean exit speeds differed by less than \SI{5}{\percent}, while mean $D_p$ was \SI{1.34}{mm}, \SI{1.44}{mm}, \SI{1.90}{mm}, and \SI{3.29}{mm}, respectively. The mean in-flight diameter was smaller for the droplets deposited on paper than for those deposited on glass, \SI{0.49}{mm} compared with \SI{0.65}{mm}, but the mean wet deposit diameter was \SI{74}{\percent} larger on paper. The event-wise ratios $D_p/D_0$ are reported in Supporting Information Table~S10. These ratios also distinguish glass and paper from the polymer films, but do not clearly separate PET from Kapton relative to the observed scatter.

The mean wet deposit diameters follow the same substrate ordering as the mean maximum widths of the dried printed traces. The differences are therefore not restricted to lines formed by overlapping droplets. Spreading after impact and liquid uptake into porous paper are possible explanations \cite{Yarin2006,Josserand2016,Bonn2009,Washburn1921}. These measurements do not identify the surface properties responsible; contact angles of the modified ink were not measured. The isolated-droplet deposits were measured before drying, whereas the printed traces were measured after drying. Particle redistribution during drying may therefore contribute to the final trace dimensions \cite{Deegan1997}, but its contribution was not measured separately.

\subsection{Dried trace width and area}

After one deposition cycle, the mean maximum trace width is \SI{1.39}{mm} on PET, \SI{1.41}{mm} on Kapton, \SI{1.98}{mm} on glass, and \SI{3.71}{mm} on paper (Figure~\ref{fig:morph}c and Table~\ref{tab:morph}). The largest and smallest means differ by a factor of 2.7. The mean area covered by dried ink ranges from approximately \SI{6.1}{mm^2} on the polymer films to \SI{26.5}{mm^2} on paper, a factor of 4.3. Paper traces also have a lower mean aspect ratio, $L_f/W_\mathrm{max}=2.60\pm0.45$, than PET or Kapton (Table~\ref{tab:morph}). Representative images are shown in Figure~\ref{fig:spread}c--f.

These measurements characterize the combined result of the ink, substrate, and deposition procedure. They do not isolate substrate effects because the number of gap-filling ejections and deposited volume were not standardized.

\subsection{Effect of repeated deposition cycles}
\label{sec:cycles}

\begin{figure}[t]
  \centering
  \includegraphics[width=\textwidth, height=0.72\textheight, keepaspectratio]{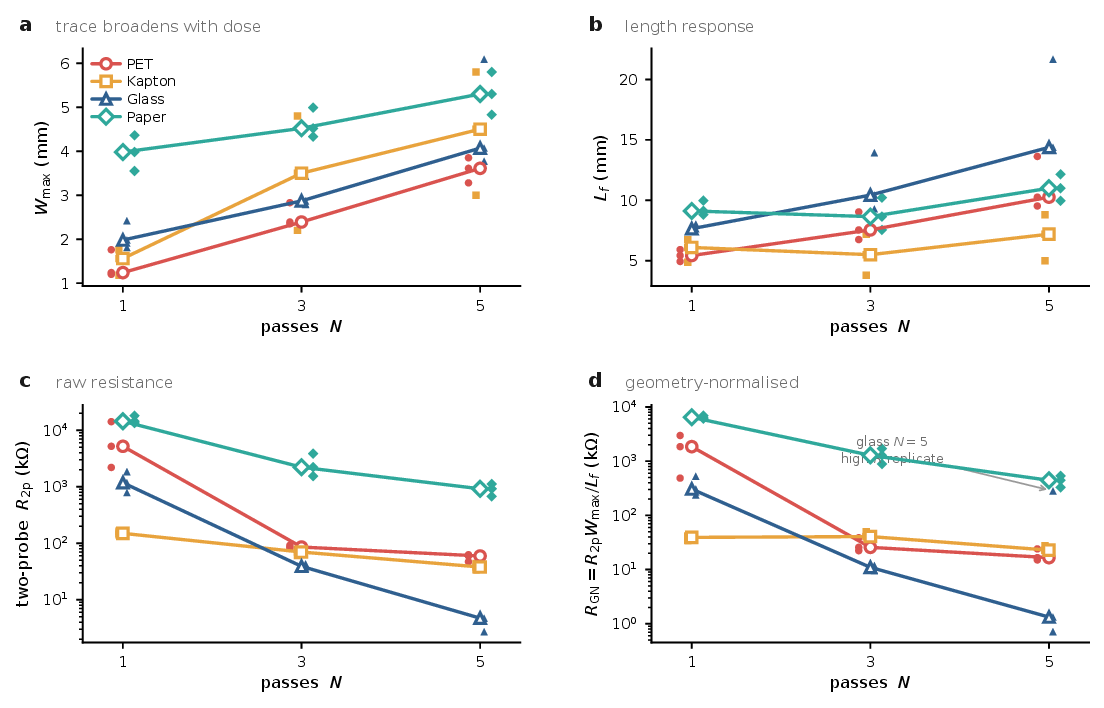}
  \caption{\textbf{Trace dimensions and resistance versus deposition-cycle count.} (a)~Maximum width $W_\mathrm{max}$ and (b)~length $L_f$. (c)~Measured two-probe resistance $R_\mathrm{2p}$ and (d)~the descriptive scaled resistance $R_\mathrm{GN}=R_\mathrm{2p}W_\mathrm{max}/L_f$. Resistance axes are logarithmic. Open symbols joined by lines are medians of three traces; smaller filled symbols are the individual measurements. The \SI{980}{k\ohm} glass measurement at $N=5$ is retained. Panel (d) does not distinguish geometric changes from changes in electrical connectivity.}
  \label{fig:cycles}
\end{figure}

Each trace was measured after one, three, and five deposition cycles, with printing continued on the same specimen after each measurement, so the three cycle counts are paired rather than independent (Figure~\ref{fig:cycles} and Table~\ref{tab:cycles}).

\subsubsection{Two-probe resistance}
From one to five cycles, median two-probe resistance decreases from \SI{150}{k\ohm} to \SI{38}{k\ohm} on Kapton, from \SI{14.46}{M\ohm} to \SI{921}{k\ohm} on paper, from \SI{5.20}{M\ohm} to \SI{59.6}{k\ohm} on PET, and from \SI{1.18}{M\ohm} to \SI{4.73}{k\ohm} on glass. The corresponding reduction factors are 3.95, 15.70, 87.25, and 249.47. Paper has the highest median resistance after five cycles; glass has the lowest.

\subsubsection{Variation among repeat prints}
The largest variation occurs for glass at five cycles, with resistances of \SI{2.73}{k\ohm}, \SI{4.73}{k\ohm}, and \SI{980}{k\ohm}. This condition has both the lowest median resistance and the widest observed range. The cause of the high-resistance measurement was not identified, and it is retained in every figure and summary. For the other eleven conditions, the ratio of the largest to smallest measured resistance is no greater than 6.5. These ranges describe three repeat prints per condition, not between-batch reproducibility.

\subsubsection{Trace dimensions}
Median maximum width increases from one to five cycles by factors of 1.33 on paper, 2.06 on glass, 2.58 on Kapton, and 2.91 on PET. Median length also increases, by factors of 1.21, 1.88, 1.19, and 1.89, respectively. The resistance comparisons therefore involve changes in both trace width and electrical path length.

\subsubsection{Resistance scaled by trace dimensions}
As a secondary description, the measured resistance is multiplied by the width-to-length ratio of the same trace:
\begin{equation}
R_\mathrm{GN}=R_\mathrm{2p}\frac{W_\mathrm{max}}{L_f}.
\label{eq:rs}
\end{equation}
This is a length- and maximum-width-scaled two-probe resistance, not an intrinsic sheet resistance. It retains contact resistance and does not account for film thickness, variations in width along the trace, or the internal current distribution. It therefore does not separate geometric changes from changes in electrical connectivity. It does, however, indicate how much the resistance decreases as the printing continues.

From one to five print cycles, the median $R_\mathrm{GN}$ decreases by factors of 1.75 on Kapton, 14.55 on paper, 111.56 on PET, and 229.76 on glass. These values summarize the measurements after the stated scaling; Kapton in particular appears to improve solely due to an increase in the width of the printed line.

One feature of the length data deserves comment. Trace length grows with pass count on PET, by a factor of 1.89, and on glass, by 1.88, but stays nearly constant on Kapton, at 1.19, and on paper, at 1.21 (Fig.~\ref{fig:spread}b). Repeated printing cycles with fixed conditions should ideally leave $L_f$ roughly independent of the number of passes, as it is on Kapton and paper. The growth on PET and glass therefore indicates the accumulation of material accumulating that spreads along the trace axis as well as across it, which means that on those two substrates $R_\mathrm{GN}$ normalizes over a path that itself lengthens with the number of passes made during droplet deposition. We examine this in greater detail in Section~\ref{sec:map}.

\begin{table}[t]
\centering
\caption{Trace dimensions and resistance for $N=1$, 3, and 5 deposition cycles. Entries are medians of three traces per substrate and cycle count. Dimensions and resistance were measured on the same specimen, and each trace was re-measured after each cycle count, so the values at $N=1$, 3, and 5 are paired. The median $R_\mathrm{GN}$ is calculated from the three trace-wise values, not from the separate medians of $R_\mathrm{2p}$, $W_\mathrm{max}$, and $L_f$. Individual measurements are in Supporting Information Table~S5. The five-cycle glass resistances range from \SI{2.73}{k\ohm} to \SI{980}{k\ohm}.}
\label{tab:cycles}
\small
\setlength{\tabcolsep}{4.5pt}
\begin{tabular}{@{}lccccc@{}}
\toprule
Substrate & $N$ & $L_f$ & $W_\mathrm{max}$ & $R_\mathrm{2p}$ & $R_\mathrm{GN}$ \\
          &     & (mm)  & (mm)             & (k$\Omega$)     & (k$\Omega$) \\
\midrule
PET     & 1 & 5.43  & 1.24 & 5200  & 1853 \\
        & 3 & 7.55  & 2.39 & 85.8  & 25.7 \\
        & 5 & 10.26 & 3.61 & 59.6  & 16.6 \\
\addlinespace
Kapton  & 1 & 6.10  & 1.56 & 150   & 39.2 \\
        & 3 & 5.32  & 3.05 & 70    & 41.3 \\
        & 5 & 7.23  & 4.02 & 38    & 22.4 \\
\addlinespace
Glass   & 1 & 7.65  & 1.98 & 1180  & 305 \\
        & 3 & 10.43 & 2.87 & 39.1  & 11.0 \\
        & 5 & 14.38 & 4.07 & 4.73  & 1.33 \\
\addlinespace
Paper   & 1 & 9.12  & 3.98 & 14460 & 6456 \\
        & 3 & 8.65  & 4.52 & 2222  & 1282 \\
        & 5 & 11.00 & 5.30 & 921   & 444 \\
\bottomrule
\end{tabular}
\end{table}

\subsection{Comparison of trace width and resistance}
\label{sec:map}

\begin{figure}[t]
  \centering
  \includegraphics[width=\textwidth, height=0.72\textheight, keepaspectratio]{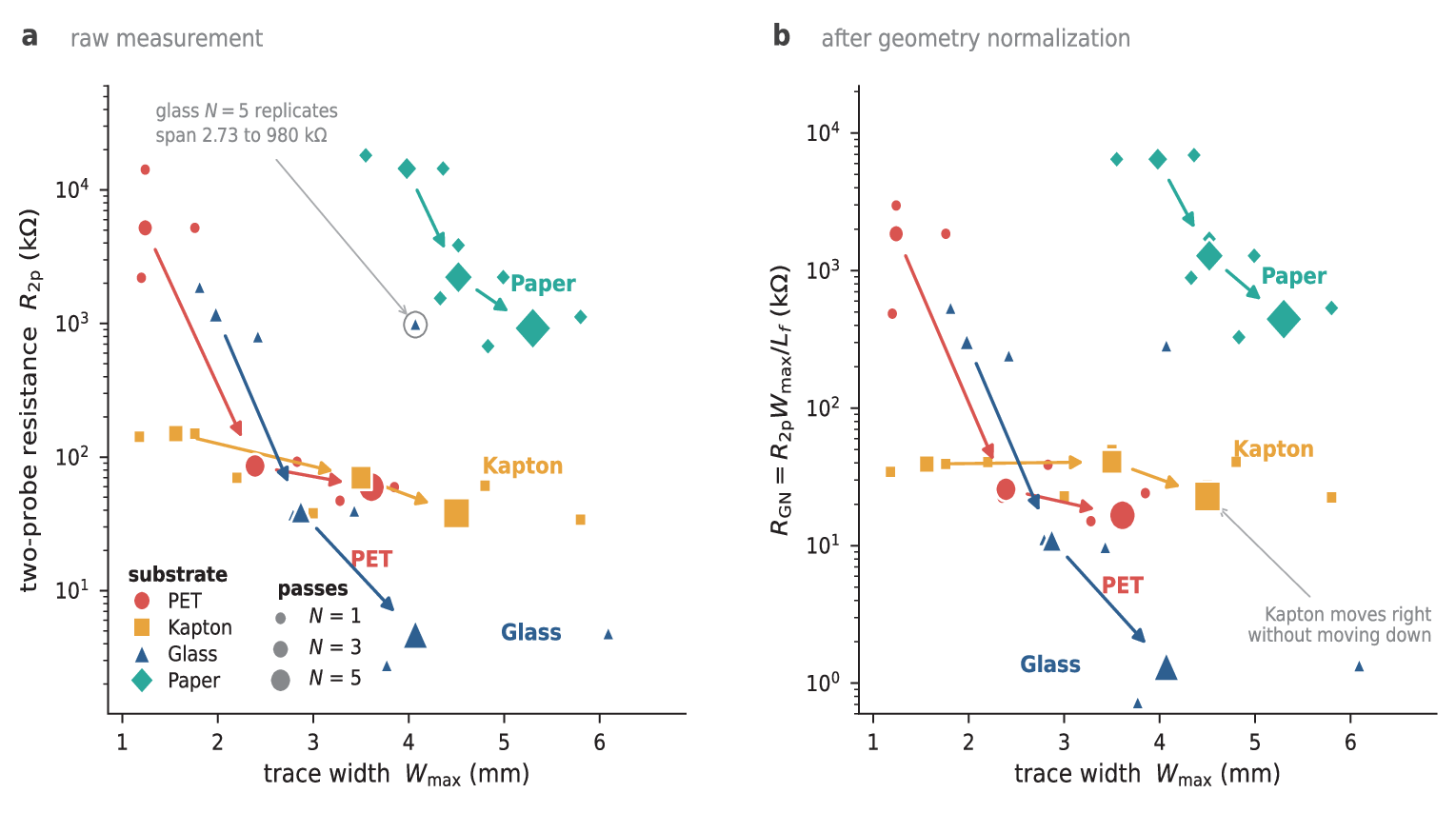}
  \caption{\textbf{Comparison of maximum trace width and resistance.} (a)~Measured two-probe resistance $R_\mathrm{2p}$ against $W_\mathrm{max}$. Larger symbols show condition medians; smaller symbols show individual traces. Symbol size increases from $N=1$ to 3 to 5 deposition cycles, and arrows connect the corresponding medians. The circled point is the \SI{980}{k\ohm} glass measurement at $N=5$. (b)~The same comparison using the descriptive scaled resistance $R_\mathrm{GN}$ from Eq.~\eqref{eq:rs}. This scaling does not isolate electrical connectivity.}
  \label{fig:map}
\end{figure}

Figure~\ref{fig:map}a plots measured two-probe resistance against maximum trace width for each substrate and cycle count. This shows the widths and resistances obtained together under the tested printing conditions, including their variation among repeat prints. Figure~\ref{fig:map}b shows the same measurements using $R_\mathrm{GN}$; this secondary plot has the limitations stated in Section~\ref{sec:cycles}.

Glass at five cycles has the lowest median resistance, \SI{4.73}{k\ohm}, but its individual values span \SIrange{2.73}{980}{k\ohm}. At three cycles, glass has a median resistance of \SI{39.1}{k\ohm}, a median maximum width of \SI{2.87}{mm}, and a much narrower observed resistance range. PET at three cycles has a smaller median width, \SI{2.39}{mm}, with a median resistance of \SI{85.8}{k\ohm}. These examples illustrate the measured relationship between line dimensions and resistance.

\subsection{A printed trace in a simple LED circuit}
\label{sec:led}

\begin{figure}[t]
  \centering
  \includegraphics[width=0.92\textwidth, height=0.72\textheight, keepaspectratio]{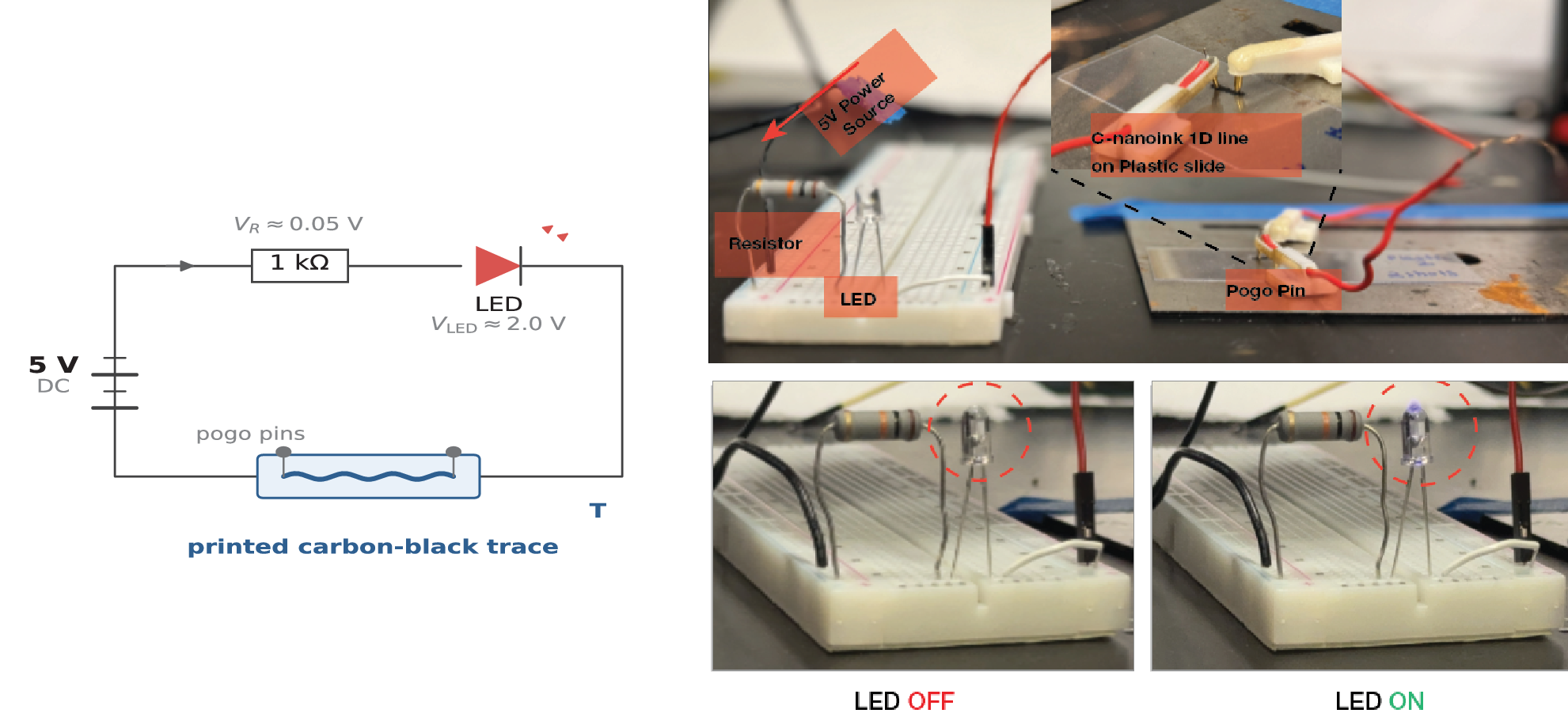}
  \caption{\textbf{A printed carbon-black trace completes an LED circuit.} Left: circuit schematic showing a \SI{5}{V} supply, a \SI{1}{k\ohm} resistor, an LED, and the printed trace contacted by pogo pins. Right: assembled circuit and views of the LED before and after the trace completes the circuit. The trace was printed upon PET using five deposition cycles, replicate 2, with $R_\mathrm{2p}=\SI{59.60}{k\ohm}$, $L_f=\SI{9.53}{mm}$, and $W_\mathrm{max}=\SI{3.85}{mm}$. The estimated current was \SI{49.5}{\micro\ampere} for an assumed LED forward voltage of \SI{2.0}{V}; the current and component voltage drops shown in the schematic were calculated, not directly measured. A video of the illuminated LED is provided in the Supporting Information.}
  \label{fig:led}
\end{figure}

A five-cycle PET trace, replicate 2, was connected in series with a \SI{5}{V} DC supply, a \SI{1}{k\ohm} resistor, and a light-emitting diode (LED). Pogo pins contacted the trace, whose measured resistance was \SI{59.60}{k\ohm}, length \SI{9.53}{mm}, and maximum width \SI{3.85}{mm}. The LED illuminated when the trace completed the circuit (Figure~\ref{fig:led}).

Using the measured trace resistance, the current is estimated as
\begin{equation}
I=\frac{V_\mathrm{supply}-V_\mathrm{LED}}{R_\mathrm{series}+R_\mathrm{2p}}.
\label{eq:led}
\end{equation}
An assumed LED forward voltage of \SI{2.0}{V} gives \SI{49.5}{\micro\ampere}. Varying that assumption from \SI{1.8}{V} for a putative red LED to \SI{3.2}{V} for a blue LED gives approximately \SIrange{30}{53}{\micro\ampere}. The observed illumination demonstrates electrical continuity through the printed trace at the limited currents required for an LED to operate for a few hours.

\subsection{Scope and limitations}
\label{sec:scope}

The printed lines are millimeter-scale features. This study compares their dimensions and resistance across the tested substrates and deposition-cycle counts; it does not establish high-resolution or absolute-target printing. The ejection angles used in Eq.~\eqref{eq:lgeo} were measured from the printing results rather than predicted from an independently applied calibration.

The five morphology traces per substrate and three electrical traces per condition were repeat prints from the same ink batch and substrate coupon. The reported variation therefore does not include between-batch or between-coupon variability. Gap-filling ejections were added as needed and were not counted, so differences between substrates cannot be attributed to substrate properties at a fixed deposited volume. The isolated-droplet measurements do not determine how much ink was used to print each line.

The paper was used as received, whereas the three non-porous substrates were cleaned. The paper comparison consequently includes a difference in surface preparation. Wetting, liquid penetration, film thickness, and the mechanisms of the resistance changes were not measured separately. Two-probe resistance includes contact resistance, and the traces do not have uniform cross-sections.

The deposits were dried at room temperature rather than sintered. The supplier's resistivity for ink cured at \SI{100}{\celsius} therefore does not characterize these traces. Bending, adhesion, and cycling were not tested, so the results demonstrate deposition on flexible substrates rather than complete flexible electronics performance.

\section{Conclusion}

Angle-steered acoustic jetting produced continuous carbon-black traces on PET, Kapton, glass, and paper using the same initial steering settings followed by additional droplets to close gaps. The mean dried trace lengths were 79\%, 89\%, 105\%, and 136\% of the geometric span on these substrates, respectively. The mean maximum trace width varied from \SI{1.39}{mm} to \SI{3.71}{mm}.

Increasing the number of deposition cycles from one to five increased median width by factors of 1.33--2.91 and reduced median two-probe resistance by factors of 3.95--249. Glass at five cycles had the lowest median resistance, \SI{4.73}{k\ohm}, but individual values ranged from \SI{2.73}{k\ohm} to \SI{980}{k\ohm}. A five-cycle PET trace completed an LED circuit.

The results compare line dimensions and electrical resistance for the substrates and printing procedure tested. Because the number of gap-filling ejections was not recorded, they do not isolate substrate effects at an equal deposited ink volume. They demonstrate nozzle-free printing of electrically continuous carbon-black lines and document the variation in the resulting traces.

\section{Experimental Section}

\subsection*{Ink}
The working fluid was an aqueous carbon-black ink (HPR-059, NovaCentrix), supplied at \SI{10}{wt\percent} carbon black. It was mixed with deionized water at an ink-to-water volume ratio of 30:70, with sodium dodecyl sulfate and glycerol added at concentrations of \SI{0.01}{wt\percent} and \SI{1.0}{wt\percent}, respectively. The printed fluid therefore carried approximately \SI{3}{wt\percent} carbon black before droplet ejection and deposition. The mixture was sonicated for \SI{5}{min} immediately before printing. The surfactant lowers surface tension and promotes clean pinch-off at the acoustic focus; the glycerol slows evaporation from the pendant parent drop over the multi-pass sequences used for the droplet depositions. All traces were dried at room temperature without sintering. The supplier's resistivity of \SIrange{0.7}{0.9}{\ohm\cm} for the unmodified ink cured at a minimum of \SI{100}{\celsius} is not used as a measured property of these deposits.

\subsection*{Substrates}
The substrates were soda-lime glass microscope slides (\SI{1}{mm} thick), polyimide film (Kapton, \SI{0.125}{mm}), PET sheet (\SI{0.25}{mm}), and Whatman Grade 41 cellulose filter paper (GE Healthcare, catalog 1441-866; \SI{220}{\micro\metre} thick). The three non-porous substrates were wiped with deionized water and air dried; the paper was used as received. No coating or additional surface treatment was applied. Each substrate was held flat at $L=\SI{5.20}{mm}$ below the ejector.

\subsection*{Acoustic device}
Surface acoustic wave devices were fabricated on \SI{127.68}{\degree} Y-rotated, X-propagating \ce{LiNbO3} (Roditi Ltd., UK) and designed to operate near \SI{40}{MHz}, with two opposing focused interdigital transducers of 20 finger pairs each arranged in a mirrored arc so that the two acoustic beams converge at the parent drop \cite{Mei2020}.

\subsection*{Actuation}
The two transducers were driven independently from a dual-channel function generator (WF1968, NF Corporation, Japan) through broadband RF amplifiers (5U1000, Amplifier Research) with sinusoidal RF bursts at the device operating frequency of \SI{37.74}{MHz}. Focal vibrational velocity was calibrated by laser Doppler vibrometry (UHF-120, Polytec, Germany) using the linear relation $\dot{\xi} = 5.24\,V_\mathrm{pp} + 0.05$ in \si{m.s^{-1}}, which converts the applied burst amplitude into the acoustic velocity used throughout.

Each transducer $i$ received a burst of duration $t_i$ and focal vibrational velocity $\dot{\xi}_i$. Steering was set by the vibrational velocity ratio
\begin{equation}
r = \dot{\xi}_1/\dot{\xi}_2,
\label{eq:ratio}
\end{equation}
The arithmetic mean burst duration and arithmetic mean vibrational velocity are
\begin{equation}
\bar{t} = \tfrac{1}{2}(t_1+t_2), \qquad
\bar{\dot{\xi}} = \tfrac{1}{2}(\dot{\xi}_1+\dot{\xi}_2).
\label{eq:means}
\end{equation}
A ratio of unity drove the pair symmetrically, causing the droplet to be ejected vertically, defining the zero-angle reference; ratios below and above unity steered the jet to either side. The ratio was stepped through the five values $r = 0.2$, 0.4, 1.0, 2.5 and 5.0, the same reciprocal-paired set used in the companion study \cite{Islam2026}.

The burst durations were equal, $t_1=t_2=\SI{0.66}{ms}$, and the arithmetic mean generator amplitude was fixed at $\bar{V}_\mathrm{pp}=\SI{0.45}{V}$. The calibration gives $\bar{\dot{\xi}}=\SI{2.41}{m.s^{-1}}$. Steering was obtained by changing the division of amplitude between the channels while keeping $V_{\mathrm{pp},1}+V_{\mathrm{pp},2}=\SI{0.900}{V}$. These settings fix the stated arithmetic means, not the total acoustic power. The amplitude pairs in Supporting Information Table~S1 were reconstructed from the reported mean, requested velocity ratios, and calibration; they were not recovered from a generator log. The parent-drop volume was nominally \SI{1.4}{\micro\litre} and was maintained by back-pressure control.

\subsection*{Ejection conditions}
At $r=1$, high-speed imaging at \SI{4000}{fps} was used to classify ejection while varying burst duration. The reported single-droplet interval was \SIrange{0.600}{0.700}{ms} for a \SI{1.4}{\micro\litre} parent drop. Printing used $\bar{t}=\SI{0.66}{ms}$ and $\bar{V}_\mathrm{pp}=\SI{0.45}{V}$, with the channel split varied to obtain the five drive ratios. Single-droplet ejection was reported at each ratio under these settings.

A simplified extrapolation of the companion model, $\Upsilon=K\bar{t}\bar{\dot{\xi}}^3f(r)$ with $f(r)=8(r^3+1)/(r+1)^3$ and constant $K$, predicts a departure from the balanced-condition single-droplet interval at the four asymmetric ratios \cite{Connacher2020,Islam2026}. This differs from the reported ejection classifications. The comparison is retained in Supporting Information Section~S1.2 and Table~S2. Because other terms included in $K$ may change with actuation, the discrepancy does not identify the cubic velocity dependence as its cause. The operating settings are reported from the experiments rather than established by this extrapolation.

\subsection*{Printing and deposition cycles}
A deposition cycle began with one ejection at $r=1$, followed by one at each of the four asymmetric drive ratios. Additional droplets were deposited between unconnected deposits until the line was continuous. The additional ejections were not counted. One cycle therefore denotes one five-setting sequence plus its gap-filling ejections, not a known deposited volume. The limiting angles $\theta^-$ and $\theta^+$ were measured from the video of each trace.

Each trace was measured after one, three, and five cycles, and further cycles were applied to the same specimen after each measurement. Within a printing run, successive cycles were separated by approximately \SI{0.5}{s}, with no stage movement between them. A Luer-lock syringe and back-pressure pump supplied the parent drop. Before each ejection, its volume was restored and checked dimensionally against the nominal \SI{1.4}{\micro\litre}. Traces were dried for \SI{24}{h} at \SI{22}{\celsius} and \SI{40}{\percent} relative humidity before measurement.

\subsection*{Isolated-droplet measurements}
A separate session recorded isolated droplets using the same ink preparation, device, source-to-substrate distance, and nominal actuation settings, $\bar{t}=\SI{0.66}{ms}$ and $\bar{V}_\mathrm{pp}=\SI{0.45}{V}$. Three ejections were recorded for each substrate at each of the five ratios, giving sixty events. Jet exit speed $U$ and in-flight droplet diameter $D_0$ were measured from the high-speed recordings. Wet deposit diameter $D_p$ was measured from optical images a few seconds after landing, before drying. It is neither the maximum transient spreading diameter nor a dried-deposit measurement. These isolated droplets were not part of the printed traces.

\subsection*{Repeat-print structure}
The observational unit was one printed trace. Five traces per substrate were used for single-cycle morphology. Three traces per substrate were measured after one, three, and five cycles, giving 36 electrical records from 12 traces. At $N=1$, those three traces were morphology traces 1--3, so the two datasets overlap. Dimensions and resistance were measured on the same specimen. Within each condition, traces were printed sequentially from the same ink batch onto the same substrate coupon; they were technical repeat prints, not independent preparations. The reported variation does not include between-batch or between-coupon variability.

\subsection*{Imaging and image analysis}
High-speed imaging used a Fastcam Mini UX100 (Photron) at \SI{4000}{fps} with a \SI{105}{mm} f/2.8 Micro-NIKKOR lens under diffuse LED back-illumination, and was used both to classify ejection regime and to read $\theta^-$ and $\theta^+$ for each trace.

Dried traces were imaged with a physical ruler in the field of view. Each image was calibrated separately because magnification varied. A Python routine converted the image to grayscale and thresholded it to produce a binary mask of the dried ink deposit. Trace length $L_f$ was measured along the principal trace axis. Maximum width $W_\mathrm{max}$ and mean width $W_\mathrm{mean}$ were measured perpendicular to that axis, and the area covered by dried ink was obtained from the mask area. The reported procedure used the same segmentation settings for both trace datasets.

\subsection*{Electrical measurement}
Two-probe resistance was measured after drying using a Keysight U1282A handheld digital multimeter and its supplied probes. Contacts were placed at opposite ends of each dried trace, and the nominal electrical path length was taken as the measured $L_f$. Contact resistance is included, and no measured value was excluded. The secondary quantity $R_\mathrm{GN}$ was calculated for each specimen using Eq.~\eqref{eq:rs}. Film thickness, internal current paths, and separate contact resistance were not measured; intrinsic sheet resistance, conductivity, and resistivity are therefore not reported.

\section*{Supporting Information}
Supporting Information contains the reported process settings, reconstructed channel amplitudes, ejection classifications and their comparison with the simplified model, individual trace dimensions and resistances, isolated-droplet measurements, image-analysis description, and LED current calculations. It also identifies the accompanying image and video files.

\section*{Acknowledgements}
The authors are grateful to the Office of Naval Research, United States (grant 13423461)
and the National Science Foundation (grant ECCS 2314118) for support of this work, and to
the University of California San Diego for support through the Penner Endowed Chair of
Engineering and Physics.

\section*{Conflict of Interest}
The authors declare no conflict of interest.

\section*{Author Contributions}
Md Aminul Islam: investigation, formal analysis, visualization, writing (original draft).
Sara Adibi: methodology, formal analysis, writing (review and editing). James Friend:
conceptualization, supervision, funding acquisition, writing (review and editing).

\section*{Data Availability Statement}
The individual trace dimensions, two-probe resistances, and isolated-droplet measurements reported in this study are provided in the Supporting Information. Raw image sequences and analysis scripts are available from the corresponding author on reasonable request.

\bibliographystyle{apsrev4-2}
\bibliography{bib}

\end{document}